\documentclass{article}

\usepackage{arxiv}
\usepackage[OT2, T1]{fontenc}
\usepackage[russian, english]{babel}
\usepackage{caption}
\usepackage{lscape} 
\usepackage{amsmath}
\usepackage{geometry}
\usepackage{amsthm}
\usepackage{adjustbox}
\usepackage{amsfonts}
\usepackage{mathtools}
\usepackage{verbatim}
\usepackage{algpseudocode,algorithm,algorithmicx}
\usepackage{mathtools}

\usepackage{comment}
\usepackage{verbatim, times, booktabs, dcolumn, setspace, fullpage}

\newtheorem{theorem}{Theorem}

\usepackage{graphicx}
\usepackage{wrapfig}
\usepackage{caption}
\usepackage{mathtools}
\usepackage{float}

\usepackage[english,noautotitles-r]{SASnRdisplay} 
\usepackage{natbib}
\usepackage{url}
\usepackage{subfigure}
\lstdefinestyle{r-output}{
style = r-style,
style = r-output-user,
}

\usepackage{url}            
\usepackage{booktabs}       
\usepackage{amsfonts}       
\usepackage{nicefrac}       
\usepackage{microtype}      
\usepackage{graphicx}
\usepackage{natbib}
\usepackage{doi}

\title{Testing independence in the presence of measurement errors via generalized distance correlation}

\author{ 
\href{https://orcid.org/0000-0001-8243-9794}{\includegraphics[scale=0.06]{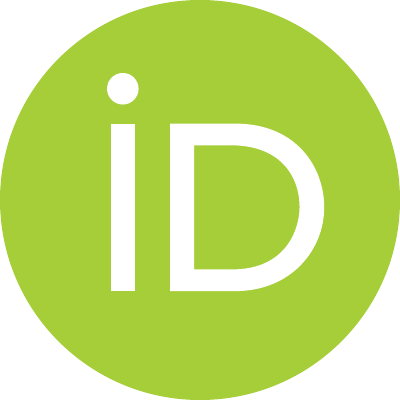}\hspace{1mm}Bojana Milo\v sevi\' c} \\
	University of Belgrade\\
        Faculty of Mathematics\\
	Belgrade, 11000, Serbia \\
	\texttt{bojana@matf.bg.ac.rs} \\
    \And
    Ana Petrovi\' c \\
	University of Belgrade\\
	Faculty of Mathematics\\
	Belgrade, 11000, Serbia \\
	\texttt{anapetrovicmasa@gmail.com} \\
	\And
}
\date{}

\begin{document}
\maketitle

\begin{abstract}
Measurement errors may distort the dependence structure between variables and substantially reduce the power of standard independence tests. We consider the problem of testing independence between latent random vectors when only their error-contaminated versions are observed. Building on the invariance property of independence under additive measurement errors, we develop a testing approach based on generalized distance correlation and investigate several choices of conditionally negative definite kernels. When repeated measurements are available, we propose a simple statistic computed from averaged observations, allowing the numbers of replicates for the two variables to differ. For directional data, the ordinary average is replaced by the circular mean. We also introduce a kernel-based modification of an existing statistic for two repeated measurements. The finite-sample behaviour of the proposed procedures is examined through an extensive simulation study involving multivariate normal, Student, mixture, and directional models. The results demonstrate that measurement errors can considerably reduce test power, whereas averaging repeated measurements generally leads to substantial improvements, particularly under moderate dependence and higher noise levels. The simulations also highlight the influence of the noise-to-signal ratio and the choice of kernel on test performance.

\textbf{keywords}: distance-covariance, repeated measurements, V-statistics, permutation bootstrap, circular data
\end{abstract}

\section{Introduction}
In modern statistical analysis, testing for independence between random variables is a widely studied problem with applications across many scientific disciplines. 
Dependence measures also play an important role in
variable screening, starting with the sure independence
screening approach of \cite{fan2008sure} and its extensions
based on distance correlation (see \cite{ZhongZhu2015})
and kernel-based methods (see e.g. \cite{MilosevicRadojevic2025}).
Unlike classical measures such as Pearson correlation, which primarily capture linear relationships and often fail in the presence of nonlinear or more complex dependencies, the  distance correlation measure {defined in \cite{szekely2007measuring}}, has been shown to be a powerful and, given its robust generalizations, highly flexible tool. It can be applied to a wide range of complex data types, including directional data (see e.g. \cite{cuparic2026flexible}).

However, a significant challenge arises in practical applications where data are contaminated by measurement errors. In many real-world scenarios, the variables of interest cannot be observed directly; instead, only noisy measurements are available. These measurement errors may weaken the observed dependence and
substantially reduce test power. A comprehensive overview of  measurement  error models can be found in \cite{YiDelaigleGustafson2021}.

To overcome this issue, recent research has focused on extending dependence measures to account for measurement errors. In this context, classical distance correlation provides a suitable framework for testing independence when observations are subject to noise (see \cite{zhang2025distance}).
To be more precise,  let $\mathbf{X} = (X_1,\dots,X_p)^\top \in \mathbb{R}^p$ and $\mathbf{Y} = (Y_1,\dots,Y_q)^\top \in \mathbb{R}^q$ denote latent random vectors of interest. Instead of observing $(\mathbf{X},\mathbf{Y})$ directly, we observe contaminated versions
\begin{align}\label{modelGreske}
\mathbf{U} = \mathbf{X} + \boldsymbol{\varepsilon}, \qquad 
\mathbf{V} = \mathbf{Y} + \boldsymbol{\delta},
\end{align}
where $\varepsilon\in\mathbb{R}^p$ and $\delta\in\mathbb{R}^q$ are 
unobservable measurement errors. We work under the classical additive 
measurement error model (see e.g \cite{CarrollEtAl2006}, \cite{YiDelaigleGustafson2021}) and assume that
\(
\mathbb{E}(\varepsilon)=\mathbf{0}_p,\;
\mathbb{E}(\delta)=\mathbf{0}_q,
\)
and that $(\mathbf{X},\mathbf{Y})$,  $\varepsilon$ and $\delta$ are mutually independent.
The latent random vectors $\mathbf{X}$ and $\mathbf{Y}$ themselves are not assumed to be
independent.

Our aim is to test
\[
H_0:\mathbf{X}\perp \mathbf{Y}
\qquad\text{against}\qquad
H_1:\mathbf{X}\not\perp \mathbf{Y},
\]
based on an i.i.d.\ sample $\{(\mathbf{U}_i,\mathbf{V}_i)\}_{i=1}^n$
from the contaminated pair $(\mathbf{U},\mathbf{V})$.



Within this framework, \cite{zhang2025distance} showed that a weighted
distance between the joint empirical characteristic function of $(\mathbf{X},\mathbf{Y})$
and the product of its marginals can be represented through a distance
covariance measure based on the contaminated vector $(\mathbf{U},\mathbf{V})$. \cite{fan2022independence} established an invariance law for independence under additive
measurement errors and proposed a test for the case of two repeated
measurements.

However, to the best of our knowledge, a flexible kernel-based treatment
that accommodates different data spaces, including both Euclidean and
directional data, and allows the numbers of repeated measurements for the
two variables to differ, has not been systematically investigated.

The main contributions of this paper are threefold. First, we extend the
kernel-based generalized distance correlation framework to independence
testing in the presence of additive measurement errors and investigate
several choices of conditionally negative definite kernels.

Second, when repeated measurements are available, we propose a simple
statistic computed from averaged observations, allowing the numbers of
replicates for the two variables to differ. For circular data, the
ordinary average is replaced by the circular mean (see e.g. \cite{MardiaJupp2000}). In the particular case
of two repeated measurements for each variable, we also introduce a
kernel-based modification of the statistic proposed by \cite{fan2022independence}.

Third, through an extensive simulation study, we investigate the effects
of the noise-to-signal ratio and the choice of kernel on the finite-sample
performance of the proposed tests, considering both Euclidean and
directional data models.


The remainder of the paper is organized as follows. Section \ref{teststat} introduces
the generalized distance covariance framework under measurement errors,
presents the invariance result, and defines the proposed statistics for
single and repeated measurements. Section \ref{empirical} describes the simulation
models and reports the finite-sample results. Section \ref{realData} contains a real data illustration. In Section \ref{conclusion}, beside concluding remarks,  we present an outlook for further research. Additional definitions and
details concerning the considered distributions are provided in the
Appendix.

\section{Generalized distance correlation under measurement errors}\label{teststat}



Distance covariance has been extended to general metric
spaces by \cite{Lyons2013}, while its connection with
reproducing kernel Hilbert space methods was established
by \cite{Sejdinovic2013}. Further generalizations based
on negative definite functions were investigated by
\cite{Bottcher2018}.
Following \cite{cuparic2026flexible}, let $\mathcal{X}$ and
$\mathcal{Y}$ denote the sample spaces of $X$ and $Y$,
respectively. For Euclidean
data, $\mathcal{X}=\mathbb{R}^{p}$ and
$\mathcal{Y}=\mathbb{R}^{q}$, while for directional data these spaces
may be spheres of possibly different dimensions.

Let
\[
K_1:\mathcal{X}\times\mathcal{X}\longrightarrow\mathbb{R}_{+},
\qquad
K_2:\mathcal{Y}\times\mathcal{Y}\longrightarrow\mathbb{R}_{+}
\]
be strongly conditionally negative definite kernels such that all
expectations appearing below are finite.

Let $(\mathbf{X}',\mathbf{Y}')$ and $(\mathbf{X}'',\mathbf{Y}'')$ be independent copies of $(\mathbf{X},\mathbf{Y})$.
The generalized kernel-based distance covariance is defined by
\[
\begin{aligned}
\operatorname{dCov}_{K}^{2}(\mathbf{X},\mathbf{Y})
={}&
\mathbb{E}\left[
K_1(\mathbf{X},\mathbf{X}')K_2(\mathbf{Y},\mathbf{Y}')
\right] 
+
\mathbb{E}\left[K_1(\mathbf{X},\mathbf{X}')\right]
\mathbb{E}\left[K_2(\mathbf{Y},\mathbf{Y}')\right] \\
&-
2\mathbb{E}\left[
K_1(\mathbf{X},\mathbf{X}')K_2(\mathbf{Y},\mathbf{Y}'')
\right],
\end{aligned}
\tag{2}
\]
where $K=(K_1,K_2)$.

The corresponding generalized distance correlation is
\[
\operatorname{dCor}_{K}^{2}(\mathbf{X},\mathbf{Y})
=
\frac{
\operatorname{dCov}_{K}^{2}(\mathbf{X},\mathbf{Y})
}{
\operatorname{dCov}_{K}(\mathbf{X},\mathbf{X})
\operatorname{dCov}_{K}(\mathbf{Y},\mathbf{Y})
},
\tag{3}
\]
provided that
\[
\operatorname{dCov}_{K}(\mathbf{X},\mathbf{X})
\operatorname{dCov}_{K}(\mathbf{Y},\mathbf{Y})>0.
\]
If the denominator is zero, we set
$\operatorname{dCor}_{K}^{2}(\mathbf{X},\mathbf{Y})=0$.

The invariance property established by \cite{fan2022independence} provides a theoretical justification for testing independence between latent random vectors using their error-contaminated counterparts. In the generalized distance covariance framework, this leads to the following result.


\begin{theorem}
\label{Teorema1}
Assume the measurement error model
\[
\mathbf{U}=\mathbf{X}+\mathbf{\varepsilon},\qquad \mathbf{V}=\mathbf{Y}+\mathbf{\delta},
\]
where \((\mathbf{X},\mathbf{Y})\), \(\mathbf{\varepsilon}\), and \(\mathbf{\delta}\) are mutually independent.
Suppose that the characteristic functions of the measurement errors are
non-vanishing,
\[
\phi_\mathbf{\varepsilon}(t)\neq0,\qquad t\in\mathbb R^p,
\]
and
\[
\phi_\mathbf{\delta}(s)\neq0,\qquad s\in\mathbb R^q.
\]
Then
\[
\mathbf{X}\perp \mathbf{Y}
\quad\Longleftrightarrow\quad
\mathbf{U}\perp \mathbf{V}.
\]
If, in addition,  all expectations entering the
definition of
\(\operatorname{dCov}_K^2(\mathbf{U},\mathbf{V})\) are finite and the underlying kernels $K_1$ and $K_2$  are strongly conditionally negative definite, then
\[
\mathbf{X}\perp \mathbf{Y}
\quad\Longleftrightarrow\quad
\operatorname{dCov}_K^2(\mathbf{U},\mathbf{V})=0.
\]
\end{theorem}
\begin{proof}
The proof follows from the fact that the null generalized distance covariance defined above, characterizes the independence of $\mathbf{U}$ and $\mathbf{V}$. The equivalence between the independence of $\mathbf{X}$ and $\mathbf{Y}$ and the independence of $\mathbf{U}$ and $\mathbf{V}$ is established in \cite{fan2022independence} and follows from relation:

\begin{align*}
    & \varphi_{\mathbf{X},\mathbf{Y}}(t,s)=\varphi_{\mathbf{U},\mathbf{V}}(t,s)\varphi^{-1}_\mathbf{\varepsilon}(t)\varphi^{-1}_\mathbf{\delta}(s)\\
    &\qquad \quad \quad \,\,= \varphi_\mathbf{U}(t)\varphi_\mathbf{V}(s)\varphi^{-1}_\mathbf{\varepsilon}(t)\varphi^{-1}_\mathbf{\delta}(s)
   =\varphi_\mathbf{X}(t)\varphi_\mathbf{Y}(s).
\end{align*}

which implies that $\mathbf{X}$ is independent of $\mathbf{Y}$. {The second assertion follows from the characterization of independence by generalized distance covariance under the stated assumptions on the kernels.}
\end{proof}

Therefore, for testing independence between $\mathbf{X}$ and $\mathbf{Y}$, based on the i.i.d. sample $\{(\mathbf{U}_i,\mathbf{V}_i)\}_{i=1,...,n}$ one can use statistic $ \widehat{\operatorname{dCor}}^2_K(\mathbf{U},\mathbf{V})$ which is the empirical counterpart of $ \operatorname{dCor}^2_K(\mathbf{U},\mathbf{V})$. Large values of the statistic are taken to be significant.

{Repeated measurements are often available in measurement error
models and can provide additional information about the latent
variables and the error distribution (see, e.g.,
\cite{Delaigle2008}). }
$$\mathbf{U}^j=(\mathbf{U}^j_1,\mathbf{U}^j_2,...,\mathbf{U}^j_n),\, j\in\{1,...,m_1\},$$
$$\mathbf{V}^j=(\mathbf{V}^j_1,\mathbf{V}^j_2,...,\mathbf{V}^j_n),\, j\in\{1,...,m_2\}.$$

{

We assume that they satisfy
\begin{align*}
\mathbf{U}_i^j=\mathbf{X}_i+\varepsilon_i^j,\quad j=1,\ldots,m_1,
\qquad
\mathbf{V}_i^k=\mathbf{Y}_i+\delta_i^k,\quad k=1,\ldots,m_2,
\end{align*}
for $i=1,\ldots,n$, where the measurement errors
are centered, mutually independent, independent of
$(\mathbf{X}_i,\mathbf{Y}_i)$, and have non-vanishing characteristic
functions. The observations and their associated
measurement errors are assumed to be independent
across $i$.

}

\cite{fan2022independence} consider the case of $m_1=m_2=2$  and propose statistic
$$\widehat\rho^2=\frac{\nu_n^2(\mathbf{U}^1,\mathbf{V}^1)+\nu_n^2(\mathbf{U}^1,\mathbf{V}^2)+\nu_n^2(\mathbf{U}^2,\mathbf{V}^1)+\nu_n^2(\mathbf{U}^2,\mathbf{V}^2)}{4\nu_n(\mathbf{U}^1,\mathbf{U}^2)\nu_n(\mathbf{V}^1,\mathbf{V}^2)},$$

where for the sample $\{(\mathbf{U}_i,\mathbf{V}_i)\}_{i=1,...,n}$, $\nu^2_n$ is defined as
\begin{align*}
    &\nu^2_n(\mathbf{U},\mathbf{V})=\frac{1}{n^2}\sum_{(i,j)}||\mathbf{U}_i-\mathbf{U}_j||\,||\mathbf{V}_i-\mathbf{V}_j||-\frac{2}{n^3}\sum_{(i,j,k)}||\mathbf{U}_i-\mathbf{U}_j||\,||\mathbf{V}_i-\mathbf{V}_k||\\
    &\qquad \quad \quad \,\,+\frac{1}{n^4}\sum_{(i,j,k,l)}||\mathbf{U}_i-\mathbf{U}_j||\,||\mathbf{V}_k-\mathbf{V}_l||.
\end{align*}

As an alternative we propose statistic 
$T_K$ obtained using the sample of average values. i.e.
$$\{(\bar{\mathbf{U}}_{m_1}^i,\bar{\mathbf{V}}_{m_2}^i)\}_{i=1,...,n},$$
where $\bar{\mathbf{U}}_{m_1}^i=\frac{1}{m_1}\sum_{j=1}^{m_1}\mathbf{U}^j_i$ and $\bar{\mathbf{V}}_{m_2}^i=\frac{1}{m_2}\sum_{j=1}^{m_2}\mathbf{V}^j_i$. Numbers of repeated measurements for variables $\mathbf{X}$ and $\mathbf{Y}$, $m_1$ and $m_2$, respectively, may differ. The subscript $K$ specifies the kernel $K=(K_1,K_2)$ employed in the construction of the statistic,i.e.

\begin{align*}
T_K=\widehat{\operatorname{dCor}}^2_K(\mathbf{\bar{U}}_{m_1},\mathbf{\bar{V}}_{m_2})=\frac{\widehat{\operatorname{dCov}}_K^2(\mathbf{\bar{U}}_{m_1},\mathbf{\bar{V}}_{m_2})}{\widehat{\operatorname{dCov}}_K(\mathbf{\bar{U}}_{m_1},\mathbf{\bar{U}}_{m_1})\widehat{\operatorname{dCov}}_K(\mathbf{\bar{V}}_{m_2},\mathbf{\bar{V}}_{m_2})} .  
\end{align*}
 Here, $\widehat{\operatorname{dCov}}_K^2(\mathbf{\bar{U}}_{m_1},\mathbf{\bar{V}}_{m_2})$ denotes the empirical kernel-based distance covariance, defined by

\begin{align*}
&\widehat{\operatorname{dCov}}_K^2(\mathbf{\bar{U}}_{m_1},\mathbf{\bar{V}}_{m_2})=\frac{1}{n^2}\sum_{(i,j)}K_1(\mathbf{\bar{U}}^i_{m_1},\mathbf{\bar{U}}^j_{m_1})\,K_2(\mathbf{\bar{V}}^i_{m_2},\mathbf{\bar{V}}^j_{m_2})-\frac{2}{n^3}\sum_{(i,j,k)}K_1(\mathbf{\bar{U}}^i_{m_1},\mathbf{\bar{U}}^j_{m_1})\,K_2(\mathbf{\bar{V}}^i_{m_2},\mathbf{\bar{V}}^k_{m_2})\\&\qquad \quad \quad \qquad+\frac{1}{n^4}\sum_{(i,j,k,l)}K_1(\mathbf{\bar{U}}^i_{m_1},\mathbf{\bar{U}}^j_{m_1})\,K_2(\mathbf{\bar{V}}^k_{m_2},\mathbf{\bar{V}}^l_{m_2}).
\end{align*}

{Under the preceding assumptions on repeated measurements, Theorem ~\ref{Teorema1} implies }

\[
\mathbf{X}\perp \mathbf{Y}
\quad\Longleftrightarrow\quad
\operatorname{dCov}_{K}^{2}
\bigl(\overline {\mathbf{U}}_{m_1},\overline {\mathbf{V}}_{m_2}\bigr)=0.
\]

\begin{figure}[H]
    \centering
 \includegraphics[scale=0.5]{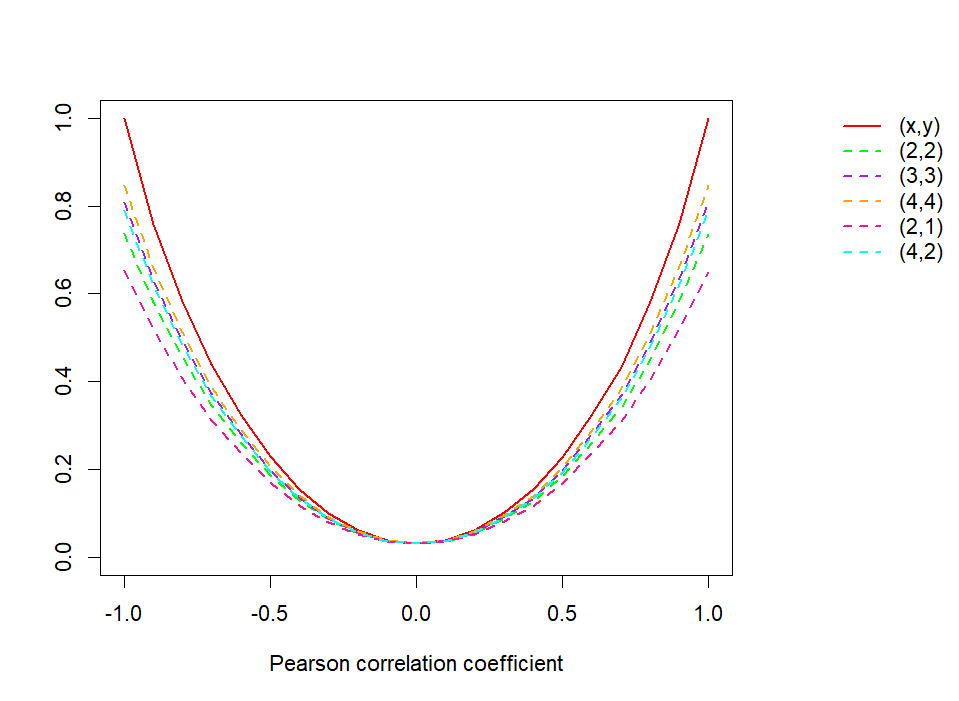}
    \caption{Comparison of the average values of the test statistic $T_E$, computed over 1000 replications, for different values of $m_1$ and $m_2$,
     with the empirical $\operatorname{dCor}^2(\mathbf{X},\mathbf{Y})$, for a sample size of $n=100$ and a measurement error standard deviation of 0.5. The $y$-axis shows the average statistic values, while the $x$-axis represents the population Pearson correlation coefficient. The solid line corresponds to average values of $\widehat{\operatorname{dCor}}^2$ obtained from samples unaffected by measurement error, whereas the dashed lines represent average values of $T_E$ obtained from repeated measurements subject to measurement error. The numbers of repeated measurements, $(m_1,m_2)$, are given in parentheses.}
\label{fig:poredjenjeViseMerenja}
\end{figure}

Figure \ref{fig:poredjenjeViseMerenja} shows that the proposed test statistic $T_K$ approaches the \textcolor{black}{square of the} distance covariance computed from uncontaminated data (red curve) as the number of repeated measurements increases. 

For comparison purposes, we also propose a kernel-based modification of the statistic $\hat{\rho}^2$
$$\widehat\rho^2_K=\frac{\widehat{\operatorname{dCov}}_K^2(\mathbf{U}^1,\mathbf{V}^1)+\widehat{\operatorname{dCov}}_K^2(\mathbf{U}^1,\mathbf{V}^2)+\widehat{\operatorname{dCov}}_K^2(\mathbf{U}^2,\mathbf{V}^1)+\widehat{\operatorname{dCov}}_K^2(\mathbf{U}^2,\mathbf{V}^2)}{4\widehat{\operatorname{dCov}}_K(\mathbf{U}^1,\mathbf{U}^2)\widehat{\operatorname{dCov}}_K(\mathbf{V}^1,\mathbf{V}^2)}.$$

In the empirical study we will consider three kernel choices:

\begin{align*}
    &E(x,y)=||x-y||,\\
    &K_k(x,y)=\frac{||x-y||}{1+||x-y||},\\
    &K_l(x,y)=\log(1+||x-y||^2).
\end{align*}




{
For circular data, the additive measurement error model
is understood modulo $2\pi$, that is,
\begin{align*}
\mathbf{U}_i^j=(\mathbf{X}_i+\varepsilon_i^j)\bmod 2\pi,
\qquad
\mathbf{V}_i^k=(\mathbf{Y}_i+\delta_i^k)\bmod 2\pi.
\end{align*}
In this setting, the arithmetic average is replaced by
the circular mean, defined by
\begin{align*}
\overline{\mathbf{U}}_i^{\,c}
=
\operatorname{Arg}
\left(\sum_{j=1}^{m_1}e^{\mathrm{i}\mathbf{U}_i^j}\right),
\qquad
\overline{ \mathbf{V}}_i^{\,c}
=
\operatorname{Arg}
\left(\sum_{k=1}^{m_2}e^{\mathrm{i}\mathbf{V}_i^k}\right),
\end{align*}
whenever the corresponding sums are nonzero.
By the rotation equivariance of the circular mean,
we have
\[
\overline{\mathbf{U}}_i^{\,c}
=(\mathbf{X}_i+\eta_i)\bmod 2\pi,
\qquad
\overline {\mathbf{V}}_i^{\,c}
=(\mathbf{Y}_i+\xi_i)\bmod 2\pi,
\]
where
\[
\eta_i=
\operatorname{Arg}\left(
\sum_{j=1}^{m_1}e^{\mathrm{i}\varepsilon_i^j}
\right),
\qquad
\xi_i=
\operatorname{Arg}\left(
\sum_{k=1}^{m_2}e^{\mathrm{i}\delta_i^k}
\right).
\]
Thus, an analogue of Theorem 1 holds for circular
data, provided that the circular means are well
defined almost surely and the Fourier coefficients
of the induced errors $\eta_i$ and $\xi_i$ are
non-vanishing at every integer frequency.
Under these conditions,
\[
\mathbf{X}\perp \mathbf{Y}
\iff
\overline {\mathbf{U}}^{\,c}\perp\overline {\mathbf{V}}^{\,c}
\iff
\operatorname{dCov}_K^2
(\overline {\mathbf{U}}^{\,c},\overline {\mathbf{V}}^{\,c})=0,
\]
for kernels whose generalized distance covariance
characterizes independence on the circle.
}

\section{Empirical study}
\label{empirical}
Here we  explore the impact of the kernel function to the power of tests in the presence of measurement error, and  compare the proposed approach in the presence of repeated measurements with the one from \cite{fan2022independence}. For this purpose we consider several models that clearly illustrate the flexibility of the proposed approach. {
For two distributions $F$ and $G$, let $\mathbf{X}\sim F$,
$\mathbf{Z}\sim G$, and $B\sim\mathrm{Bernoulli}(p)$ be
mutually independent. We denote by
$\mathrm{Mix}(F,G,p)$ the joint distribution of
$(\mathbf{X},\mathbf{Y})$, where
\[
\mathbf{Y}=
\begin{cases}
\mathbf{X}, & B=1,\\
\mathbf{Z}, & B=0.
\end{cases}
\]
Thus, $p$ controls the degree of dependence
between $\mathbf{X}$ and $\mathbf{Y}$, with $p=0$ corresponding
to independence.

}

Beside classical models we also consider models for directional data. In particular, we consider the following classical models:
\begin{itemize}
    \item Model C1: $(\mathbf{X},\mathbf{Y})^T \sim \mathcal{N}_2(0,\Sigma) , \, \mathbf{\varepsilon},\, \mathbf{\delta} \sim \mathcal{N}(0,\sigma^2),$  \[
\Sigma =
\begin{pmatrix}
1 & r\\
r & 1
\end{pmatrix}
\] where $r \in [-1,1]$ denotes the Pearson’s correlation coefficient and $\sigma^2>0$ ;

    \item Model C2: $(\mathbf{X}, \mathbf{Y}) \sim Mix(\mathcal{N}_d(0,\Sigma),\mathcal{N}_d(0,\Sigma_1),p),\, \mathbf{\varepsilon},\, \mathbf{\delta} \sim \mathcal{N}(0,\sigma^2I_d)$, 
    
    where $$\Sigma=(0.5^{|i-j|})_{i,j \in\{1,...,d\}},$$ 
    $$\Sigma_1=(0.8^{|i-j|})_{i,j \in\{1,...,d\}}$$ and $I_d$ is the identity matrix of order $d$;

    \item Model C3: $(\mathbf{X}, \mathbf{Y}) \sim Mix(t_{\nu},t_{\nu_1},p),\, \mathbf{\varepsilon},\, \mathbf{\delta} \sim \mathcal{N}(0,\sigma^2)$;

\end{itemize}

and following  directional (circular) models:
\begin{itemize}
    \item Model D1:  $\mathbf{X}$ and $\mathbf{Y}$ are independent, $\mathbf{X} \sim  VM(0,1),\,\mathbf{Y}\sim VM(0,1),\, \mathbf{\varepsilon},\, \mathbf{\delta} \sim VM(0,\kappa)$;
    \item Model D2: $(\mathbf{X},\mathbf{Y}) \sim Mix(VM(0,1),VM(0,2),p),\, \mathbf{\varepsilon},\, \mathbf{\delta} \sim VM(0,1)$;
    \item Model D3: $(\mathbf{X},\mathbf{Y}) \sim Mix(VM(0,1),VM(0,2),p),\, \mathbf{\varepsilon},\, \mathbf{\delta} \sim VM(0,2)$;
    \item Model D4: $(\mathbf{X},\mathbf{Y}) \sim Mix(VM(0,1),VM(0,2),p),\, \mathbf{\varepsilon},\, \mathbf{\delta} \sim VM(0,5)$;
    \item Model D5: $(\mathbf{X},\mathbf{Y}) \sim Mix(VM(0,1),VM(0,2),p),\, \mathbf{\varepsilon},\, \mathbf{\delta} \sim VM(0,7)$;
    \item Model D6: $(\mathbf{X},\mathbf{Y}) \sim Mix(VM(0,1),VM(0,2),p),\, \mathbf{\varepsilon},\, \mathbf{\delta} \sim WL(0,1.04^{-1})$;
    \item Model D7: $(\mathbf{X},\mathbf{Y}) \sim Mix(WN(0,0.75),WN(\frac{\pi}{2},0.75),p),\, \mathbf{\varepsilon},\, \mathbf{\delta} \sim WL(0,1.04^{-1})$;
    \item Model D8: $(\mathbf{X},\mathbf{Y}) \sim Mix(WN(0,0.9),WN(\frac{\pi}{2},0.75),p),\, \mathbf{\varepsilon},\, \mathbf{\delta} \sim WL(0,1.04^{-1})$;
    \item Model D9: $(\mathbf{X},\mathbf{Y}) \sim Mix(WN(0,0.9),WN(\pi,0.9),p),\, \mathbf{\varepsilon},\, \mathbf{\delta} \sim WL(0,1.04^{-1})$.
\end{itemize}

In model C2 the dimension $d$ takes values 5 and 10 and in model C3  $\nu=5$ and $\nu_1$ takes values 7 and 15. In model D1 the concentration parameter $\kappa$ takes values 1, 2, 5 and 7.\\
The Appendix contains a detailed description of models components, accompanied by notation.

We also compare the tests that account for measurement error ($T_K$ and $\hat{\rho}_K^2$) with those that do not. Specifically, we consider distance correlation applied to the error-free data (${\text{DC}^2_K}$), as well as to the error-contaminated data when repeated measurements are not available ($\tilde{\rho}^2_K$). Furthermore, we investigate the influence of various factors on the performance of all considered tests, including the type and degree of dependence and the Noise-to-Signal ratio ($NSR$). It is defined as the ratio between the power of the noise and the power of the signal.

{

For Euclidean data, under the additive measurement
error model \eqref{modelGreske}, it is
\begin{align*}
\mathrm{NSR}_\mathbf{X}
=
\frac{\mathbb E\|\varepsilon\|^2}
     {\mathbb E\|\mathbf{X}\|^2},
\qquad
\mathrm{NSR}_\mathbf{Y}
=
\frac{\mathbb E\|\delta\|^2}
     {\mathbb E\|\mathbf{Y}\|^2}.
\end{align*}
For univariate variables, these expressions reduce
to the ratios of the corresponding second moments.

}

If we consider the model with circular data, where $\mathbf{X}$ and $\mathbf{\varepsilon}$ are circular random variables,  the Noise-to-Signal ratio is analogously defined as:

$$NSR_{\mathbf{X}}=\frac{1-R_\mathbf{\varepsilon}}{1-R_{\mathbf{X}}},$$
where $R_{Z}=|\mathbb{E}(e^{i\mathbf{Z}})|$ denotes the mean resultant length for a circular random variable $\mathbf{Z}$.

{
Since the null distributions of the test statistics depend on the underlying distributions, permutation resampling is used to determine the critical values. The standard permutation procedure \ref{permutation_bootstrap} is used for testing independence in a given sample, whereas its warp-speed modification (see \cite{giacomini2013warp})  is employed to reduce the computational cost of the Monte Carlo power study (see Algorithm \ref{butstrep} for details).

}

\begin{algorithm}[H]
\caption{Permutation Bootstrap algorithm for testing}
\label{permutation_bootstrap}

\begin{algorithmic}[1]

\State Based on the repeated measurements
$\mathbf{U}^j=(\mathbf{U}_1^j,\mathbf{U}_2^j,\ldots,\mathbf{U}_n^j)$,
$j=1,2,...,m_1$, and
$\mathbf{V}^j=(\mathbf{V}_1^j,\mathbf{V}_2^j,\ldots,\mathbf{V}_n^j)$,
$j=1,2,...,m_2$, compute the test statistic $\mathcal{T}\in \{T_K, \hat{\rho}^2_K,\tilde{\rho}^2_K,\operatorname{DC}_K^2\}$, where $K$ denotes the kernel;

\State 
{For $b=1,\ldots,B$, generate a random permutation
$\pi_b$ of $\{1,\ldots,n\}$ and construct $\mathbf{V}_b^{k,*}=
(\mathbf{V}_{\pi_b(1)}^k,\ldots,\mathbf{V}_{\pi_b(n)}^k),
\quad k=1,\ldots,m_2,$
while keeping all measurements of $U$ unchanged;
}

\State Based on each permuted sample, compute the test
statistic $\mathcal{T}_b^*$, for $b=1,2,\ldots,B$;

\State Let $c_\alpha$ be the $(1-\alpha)$ quantile of the
empirical distribution of the permuted test statistics
$\{\mathcal{T}_1^*,\mathcal{T}_2^*,\ldots,\mathcal{T}_B^*\}$;

\State Reject $H_0$ if $\mathcal{T}>c_\alpha$.

\end{algorithmic}
\end{algorithm}


\begin{algorithm}[H]
\caption{Warp-speed Permutation Bootstrap algorithm}
\label{butstrep}

\begin{algorithmic}[1]

\State Based on the repeated measurements $\mathbf{U}^j=(\mathbf{U}_1^j,\mathbf{U}_2^j,...,\mathbf{U}_n^j)$,  $ j=1,2,...,m_1$, and $\mathbf{V}^j=(\mathbf{V}_1^j,\mathbf{V}_2^j,...,\mathbf{V}_n^j)$,  $j=1,2,...,m_2$,   compute the test statistic $\mathcal{T}\in \{T_K, \hat{\rho}^2_K,\tilde{\rho}^2_K,\operatorname{DC}_K^2\}$, where $K$ denotes the kernel;

\State Construct bootstrap sample $\mathbf{U}^j=(\mathbf{U}_1^j,\mathbf{U}_2^j,...,\mathbf{U}_n^j)$,  $ j=1,2,...,m_1$, and $\mathbf{V}^j_B=(\mathbf{V}_{\pi(1)},^j,\mathbf{V}_{\pi(2)},^j,...,\mathbf{V}_{\pi(n)}^j)$,  $j=1,2,...,m_2$, for some random permutation $\pi:\{1,2,...,n\}\xrightarrow{} \{1,2,...,n\}$;

\State Based on the bootstrap sample  compute the test statistic $\mathcal{T}^*$;

\State  Repeat steps 1, 2 and 3 $N$ times and obtain two sequences of statistics $\{\mathcal{T}_1,\mathcal{T}_2,...,\mathcal{T}_N\}$ and $\{\mathcal{T}^*_1,\mathcal{T}^*_2,...,\mathcal{T}^*_N\}$;

\State Reject $H_0$ for the $i$-th sample, $i=1,2,...,N$, if $\mathcal{T}_i>c_\alpha$, where $c_\alpha$ is the $(1-\alpha)\%$ quantile of the empirical distribution of the bootstrap test statistics $\{\mathcal{T}^*_1,\mathcal{T}^*_2,...,\mathcal{T}^*_N\}$.

\end{algorithmic}
\end{algorithm}

Table \ref{tab:C1} presents the empirical powers of the considered tests under Model C1, where the dependence between $\mathbf{X}$ and $\mathbf{Y}$ is characterized by the Pearson correlation coefficient $r$. As expected, the power of all tests increases with the absolute value of $r$, reflecting the effect of the strength of linear dependence on their ability to detect dependence. The Noise-to-Signal ratio increases with the measurement error variance $\sigma^2$, resulting in a decrease in empirical power. The results also show that the choice of kernel has a relatively small effect on the performance of the tests. Finally, for small values of $\sigma$, the tests that account for measurement error achieve performance comparable to that of tests applied directly to the latent variables without measurement errors.

Table \ref{tab:C2} illustrates the empirical powers under Model C2, which considers multivariate observations generated from a mixture of two multivariate normal distributions with different covariance structures. The dependence structure is therefore more complex than in Model C1. The empirical power decreases as the Noise-to-Signal ratio increases, while it increases with $p$, corresponding to stronger dependence between $\mathbf{X}$ and $\mathbf{Y}$. No significant differences are observed between the two considered dimensions $d$, or between the different kernel choices. For larger values of $p$, the performance of tests $T_K$ and $\hat{\rho}^2_K$ is comparable to that of the distance correlation test $\text{DC}_K^2$. Furthermore, test $T_K$ generally exhibits better performance than test $\hat{\rho}^2_K$.

\begin{table}[H]
    \centering
    \begin{tabular}{c|c|cccccccccccc}
          $r$ & $\sigma$ & $\hat{\rho}^2_{E}$&$T_E$&$\tilde{\rho}^2_E$&$\operatorname{DC}^2_{E}$&$\hat{\rho}^2_{K_k}$&$T_{K_k}$&$\tilde{\rho}^2_{K_k}$&$\operatorname{DC}^2_{K_k}$&$\rho^2_{K_l}$&$T_{K_l}$&$\tilde{\rho}^2_{K_l}$&$\operatorname{DC}^2_{K_l}$ \\
         \hline
         &0.5& 100& 100& 100& 100& 100& 100& 100& 100& 100& 100& 100& 100\\
         -1&1.0 & 100& 100& 100& 100& 100& 100& 97& 100& 100& 100& 100& 100\\
         &1.2&  100& 100& 99& 100& 90& 100& 81& 100& 100& 100& 96& 100\\
         \hline
         &0.5&  100& 100& 100& 100& 100& 100& 100& 100& 100& 100& 100& 100\\
         -0.7&1.0 & 99& 99& 90& 100& 70& 93& 63& 100& 98& 99& 87& 100\\
         &1.2&  91& 98& 76& 100& 40& 80& 42& 100& 84& 96& 67& 100\\
         \hline
         &0.5&  99& 99& 98& 100& 92& 92& 84& 99& 99& 99& 97& 100\\
         -0.5&1.0 & 80& 87& 66& 100& 32& 57& 34& 98& 75& 83& 59& 100\\
         &1.2&  52& 76& 46& 100& 18& 46& 23& 98& 44& 70& 41& 100\\
         \hline
         &0.5&  72& 70& 62& 80& 37& 46& 25& 48& 68& 64& 60& 76\\
         -0.3&1.0 & 34& 44& 27& 82& 10& 22& 15& 57& 29& 39& 24& 80\\
         &1.2&  20& 35& 18& 82& 7& 19& 11& 57& 17& 31& 16& 80\\
         \hline
         &0.5&  6& 6& 5& 6& 6& 4& 1& 1& 6& 5& 5& 6\\
         0&1.0&  4& 5& 5& 5& 4& 5& 4& 5& 5& 6& 5& 5\\
         &1.2&  5& 5& 4& 5& 5& 5& 4& 5& 5& 5& 4& 5\\
         \hline
         &0.5&  70& 71& 66& 84& 42& 43& 27& 51& 68& 67& 60& 82\\
         0.3&1.0 & 31& 49& 26& 86& 11& 23& 16& 57& 28& 44& 23& 81\\
         &1.2&  20& 35& 17& 86& 8& 19& 11& 57& 16& 32& 17& 81\\
         \hline
         &0.5&  100& 100& 98& 100& 94&  94& 85& 99& 99& 99& 97& 100\\
         0.5&1.0 & 79& 90& 59& 100& 30& 63& 34& 98& 71& 85& 53& 100\\
         &1.2&  55& 78& 44& 100& 19& 48& 20& 98& 43& 72& 37& 100\\
         \hline
         &0.5&  100& 100& 100& 100& 100& 100& 100& 100& 100& 100& 100& 100\\
         0.7&1.0&  99& 100& 90& 100& 69& 94& 68& 100& 97& 99& 86& 100\\
         &1.2&  92& 98& 77& 100& 44& 84& 46& 100& 84& 96& 71& 100\\
         \hline
         &0.5&  100& 100& 100& 100& 100& 100& 100& 100& 100& 100& 100& 100\\
         1&1.0&  100& 100& 100& 100& 100& 100& 97& 100& 100& 100& 100& 100\\
         &1.2&  100& 100& 98& 100& 87& 100& 81& 100& 100& 100& 97& 100\\
       
    \end{tabular}
    \caption{Empirical powers in Model C1  (in \%) for n=100, $NSR_\mathbf{X}=NSR_\mathbf{Y}=\sigma^2$}
    \label{tab:C1}
\end{table}

\begin{table}[H]
    \centering
    \begin{tabular}{c|c|c|cccccccccccc}
         $\sigma$&d& p &$\hat{\rho}^2_{E}$&$T_E$&$\tilde{\rho}^2_E$&$\operatorname{DC}^2_{E}$&$\hat{\rho}^2_{K_k}$&$T_{K_k}$&$\tilde{\rho}^2_{K_k}$&$\operatorname{DC}^2_{K_k}$&$\rho^2_{K_l}$&$T_{K_l}$&$\tilde{\rho}^2_{K_l}$&$\operatorname{DC}^2_{K_l}$ \\
         
        \hline
          &&0.5  & 100& 100& 100& 100& 99& 99& 98& 100& 100& 100& 100& 100\\
         & 5&0.3  & 86& 86& 85& 88& 57& 60& 55& 66& 86& 88& 85& 90\\
         &&0.1 & 14& 14& 14& 15& 9& 10& 9& 11& 14& 14& 14& 15\\
         \cline{2-15}
         0.3&&0.5  & 100& 100& 100& 100& 94& 94& 92& 95& 100& 100& 100& 100\\
         & 10&0.3  & 82& 85& 83& 87& 43& 44& 41& 46& 75& 78& 75& 82\\
         &&0.1 &  13& 13& 13& 15& 8& 9& 8& 8& 11& 12& 12& 14\\
         \hline
         &&0.5 &100& 100& 100& 100& 93& 97& 92& 100& 100& 100& 100& 100\\
         & 5 &0.3  & 78& 83& 77& 88& 38& 52& 40& 66& 74& 83& 74& 90\\
         &&0.1 &  13& 14& 13& 15& 7& 8& 8& 11& 12& 13& 12& 15\\
         \cline{2-15}
         0.5&&0.5  & 100& 100& 100& 100& 90& 91& 85& 95& 99& 100& 99& 100\\
         & 10 &0.3  & 73& 81& 75& 87& 35& 39& 32& 46& 59& 73& 63& 82\\
         &&0.1 &  12& 13& 11& 15& 7& 8& 7& 8& 9& 11& 10& 14\\
         \hline
          &&0.5  & 97& 100& 98& 100& 69& 86& 61& 100& 94& 100& 96& 100\\
         & 5&0.3  & 56& 74& 59& 88& 19& 36& 21& 66& 42& 70& 51& 90\\
         &&0.1 & 10& 12& 11& 15& 6& 7& 6& 11& 8& 11& 9& 15\\
         \cline{2-15}
         0.8&&0.5  & 96& 100& 98& 100& 76& 83& 65& 95& 89& 99& 94& 100\\
         & 10&0.3  & 50& 71& 57& 87& 24& 29& 20& 46& 34& 59& 43& 82\\
         &&0.1 &  8& 11& 9& 15& 6& 7& 7& 8& 7& 9& 8& 14\\
         \hline
          &&0.5  & 90& 99& 92& 100& 50& 72& 40& 100& 77& 98& 85& 100\\
         & 5&0.3  & 37& 66& 45& 88& 14& 26& 15& 66& 25& 58& 37& 90\\
         &&0.1 & 8& 11& 9& 15& 6& 6& 6& 11& 6& 9& 8& 15\\
         \cline{2-15}
         1&&0.5  & 87 &99 & 94& 100& 63& 73& 46& 95& 73& 96& 83&100\\
         & 10&0.3  & 35& 63& 44& 87& 18& 24& 14& 46& 23& 49& 31& 82\\
         &&0.1 &  7& 9& 9& 15& 6& 7& 6& 8& 6& 8& 8& 14\\
      
    \end{tabular}
    \caption{Empirical powers in model C2 (in $\%$) for n=100, $NSR_\mathbf{X}=NSR_\mathbf{Y}=[\sigma^2]_{i\in\{1,...,d\}}$}
    \label{tab:C2}
\end{table}

\begin{table}[H]
\centering

 \begin{tabular}{c|c|c|c|cccccccccccc}
         $\nu_1$ & $\sigma$ & p & $NSR_\mathbf{Y}$&$\hat{\rho}^2_{E}$&$T_E$&$\tilde{\rho}^2_E$&$\operatorname{DC}^2_{E}$&$\hat{\rho}^2_{K_k}$&$T_{K_k}$&$\tilde{\rho}^2_{K_k}$&$\operatorname{DC}^2_{K_k}$&$\rho^2_{K_l}$&$T_{K_l}$&$\tilde{\rho}^2_{K_l}$&$\operatorname{DC}^2_{K_l}$ \\
         
        \hline
         &&0.5 & 0.16 & 100& 100& 99& 100& 99& 100& 97& 100& 100& 100& 99& 100\\
          &0.5&0.3  &0.17 & 82& 83& 75& 92& 68& 75& 61& 95& 83& 84& 74& 93\\
         &&0.1  & 0.18 & 21& 20& 17& 23& 12& 13& 11& 19& 19& 19& 16& 22\\
         \cline{2-16}
           &&0.5 & 0.65 & 93& 96& 82& 100& 50& 83& 55& 100& 90& 95& 76& 100\\
          7&1.0&0.3  & 0.68& 54& 64& 41& 92& 17& 39& 22& 95& 46& 59& 36& 93\\
         &&0.1  & 0.7 & 12& 14& 10& 23& 7& 9& 6& 19& 10& 13& 8& 22\\
         \cline{2-16}
           &&0.5 & 0.94 & 81& 91& 68& 100& 30& 67& 37& 100& 71& 87& 58& 100\\
          &1.2&0.3  & 0.97 & 38& 54& 30& 92& 11& 27& 14& 95& 30& 47& 25& 93\\
         &&0.1  & 1.01 & 9& 13& 8& 23& 6& 8& 6& 19& 8& 11& 7& 22\\
         \hline
         &&0.5 & 0.18 & 100& 100& 99& 100& 99& 100& 97& 100& 100& 100& 99& 100\\
          &0.5&0.3  & 0.19 & 82& 83& 74& 92& 69& 76& 59& 95& 82& 83& 72& 92\\
         &&0.1  & 0.21 & 19& 19& 16& 23& 12& 14& 11& 20& 18& 17& 14& 22\\
         \cline{2-16}
           &&0.5 & 0.71 & 95& 97& 83& 100& 48& 83& 50& 100& 90& 95& 76& 100\\
          15&1.0&0.3  & 0.77 & 54& 62& 41& 92& 18& 40& 21& 95& 45& 56& 35& 92\\
         &&0.1  & 0.83 & 11& 13& 11& 23& 7& 9& 8& 20& 10& 11& 9& 22\\
         \cline{2-16}
           &&0.5 & 1.02 & 82& 91& 68& 100& 30& 68& 35& 100& 71& 87& 57& 100\\
          &1.2&0.3  & 1.1 & 39& 53& 32& 92& 12& 28& 16& 95& 30& 45& 25& 92\\
         &&0.1  & 1.2 & 9& 11& 9& 23& 6& 7& 7& 20& 7& 10& 8& 22\\
       
    \end{tabular}

\vspace{0.5cm}

   \begin{tabular}{c|ccc}

          $\sigma$ & 0.5 & 1 & 1.2\\
        \hline
          $NSR_{\mathbf{X}}$ & 0.15 & 0.6 & 0.86 \\
      
    \end{tabular}

\caption{Empirical powers in Model C3 (in $\%$) for n=100}
\label{tab:C3}
\end{table}

Table \ref{tab:C3} illustrates the results for distributions with heavier tails, namely Student's distributions. As in the previous models, the empirical power of all tests decreases as the Noise-to-Signal ratio increases. The degrees of freedom and the choice of kernel have no significant impact on the test performance, whereas the mixture probability $p$ plays an important role, with larger values of $p$ leading to higher empirical powers. In most scenarios, among the tests based on samples with measurement errors, test $T_K$ achieves the best performance, which becomes comparable to that of test $\text{DC}_K^2$ for larger values of $p$.

\begin{table}[H]
\centering
 \begin{tabular}{c|cccccccccccc}
            
            $\kappa$ & $\hat{\rho}^2_{E}$&$T_E$&$\tilde{\rho}^2_E$&$\operatorname{DC}^2_{E}$&$\hat{\rho}^2_{K_k}$&$T_{K_k}$&$\tilde{\rho}^2_{K_k}$&$\operatorname{DC}^2_{K_k}$&$\rho^2_{K_l}$&$T_{K_l}$&$\tilde{\rho}^2_{K_l}$&$\operatorname{DC}^2_{K_l}$ \\
         \hline
         
         1& 5& 5& 6& 5& 5& 5& 6& 5& 5& 5& 6& 5\\
         2& 5& 6& 6& 5& 5& 6& 7& 5& 5& 5& 6& 5\\
         5& 5& 5& 5&5 & 4& 5& 5& 4& 5& 5& 5& 5\\
         7& 5& 5& 5& 6& 6& 6& 5& 5& 5& 5& 5& 6\\
     \end{tabular}
 \vspace{1cm}

  \begin{tabular}{c|cccc}
    $\kappa$& 1 & 2 & 5 & 7  \\
    \hline
    $NSR_{\mathbf{X}}$ & 1 & 0.55 & 0.19 & 0.13  \\
    $NSR_{\mathbf{Y}}$ & 1 & 0.55 & 0.19 & 0.13  \\
  
    \end{tabular}

\caption{Empirical sizes in Model D1 (in $\%$) for n=100}
\label{tab:D1}
\end{table}

\begin{table}[H]
\centering

\begin{tabular}{c|c|c|cccccccccccc}
         Model& p & $NSR_\mathbf{Y}$&$\hat{\rho}^2_{E}$&$T_E$&$\tilde{\rho}^2_E$&$\operatorname{DC}^2_{E}$&$\hat{\rho}^2_{K_k}$&$T_{K_k}$&$\tilde{\rho}^2_{K_k}$&$\operatorname{DC}^2_{K_k}$&$\rho^2_{K_l}$&$T_{K_l}$&$\tilde{\rho}^2_{K_l}$&$\operatorname{DC}^2_{K_l}$ \\
         \hline
         &0.5 & 1.29& 11& 30& 13& 100& 11& 25& 11&  100& 11 & 31& 13& 100\\
         D2  &0.3 &1.47&  8& 13& 8& 96& 7& 11& 7&96& 7& 13& 7&96\\
         &0.1 &1.69& 6& 6& 5& 23&  6& 6& 5& 21& 6 & 6& 5& 24\\
         \hline
         
         &0.5 &0.71&  81& 94& 67& 100& 56&89&56&100& 86&94&68&100\\
         D3 & 0.3&0.8& 30& 54& 27& 96& 18& 44& 22& 96& 35&55& 28&  96\\
         &0.1 &0.92& 7& 10&  7& 24&6 & 9&  7&22& 7&10 & 7 &25\\
         \hline
         
         &0.5 &0.25& 100& 100& 100& 100& 100& 100& 99& 100& 100& 100&100 & 100\\
         D4 &0.3 &0.28&  86& 88& 76&  96& 73 &81 &64 &   96& 87 &88 & 77&  96\\
         &0.1 &0.33& 17& 18& 14& 23&11& 14& 11& 20&18& 19& 14&  24\\
         \hline

         &0.5 &0.17& 100& 100& 100& 100&100 & 100& 100& 100& 100& 100& 100& 100\\
         D5 &0.3 &0.2& 91& 92& 84&97& 83& 86& 74&97& 92& 92& 84&97\\
         &0.1 &0.23& 18& 18& 16& 24& 14&  15& 12& 20& 18& 18& 16& 24\\
         \hline

         &0.5 &0.09&  100&  100& 100& 100&  100&  100&100& 100& 100 & 100 &100& 100\\
         D6 &0.3 &0.1& 93&  93& 90& 96& 90& 91& 84& 96& 93& 93& 90& 96\\
         &0.1 &0.12& 19& 19& 18& 22& 15& 16& 15& 20& 20& 20& 18& 23\\
         \hline
         
         &0.5 &0.08& 100&  100&100&100& 100& 100& 100&100& 100&  100& 100&100\\
         D7 &0.3 &0.09& 82 &83& 75&92& 84 &86&75&97& 81 &82&74&90\\
         &0.1 &0.12& 12&12&12&14& 11&11&10&16& 13&13&11&14\\
         \hline

         &0.5 &0.09& 96 &  97& 89&100&98 & 99&93&100& 94 & 95&87&100\\
         D8 &0.3 &0.09& 44&  51&39&76&52&61&44&94&43 &46&37&66\\
         &0.1 &0.12& 8& 8&8&10&7&8&8&13&8&8&8&10\\
         \hline

         &0.5 &0.04& 92 &   94 &83&100& 98 &99 &92&100& 90& 92&81&99\\
         D9 &0.3 &0.06& 35 &40&28&69& 48&62&41&96&34&37&28&58\\
         &0.1 &0.14& 7&8&8&11&7& 8&8&14& 8&8&8& 10\\

    \end{tabular}

\vspace{0.5cm}

  \begin{tabular}{c|cccccccc}
    Model& D2 & D3 & D4 & D5 & D6 & D7 & D8 & D9 \\
    \hline
    $NSR_{\mathbf{X}}$ & 1 & 0.55 & 0.19 & 0.13 & 0.07 & 0.15 & 0.38 & 0.38 \\

    \end{tabular}

\caption{Empirical powers in directional models (in $\%$) for n=100}
\label{tab:D}
\end{table}

Tables \ref{tab:D1} and \ref{tab:D} present the results for the circular data models D1–D9. Table \ref{tab:D1} shows empirical sizes under Model D1, in which the latent variables are independent, while Table \ref{tab:D} presents the empirical powers under the remaining models, which consider different degrees and structures of dependence between latent variables $\mathbf{X}$ and $\mathbf{Y}$. The results are consistent with those obtained for the classical models. The main factors affecting the performance of the tests are the Noise-to-Signal ratio and the degree of dependence ($p$): the power decreases as the Noise-to-Signal ratio increases and increases with stronger dependence. Among the test statistics that account for measurement errors, $T_K$ most frequently achieves the highest power.
An interesting observation concerns Models D7–D9, for which the test based on the $K_K$ kernel achieves the highest power among the considered tests. This suggests that the $K_K$ kernel performs particularly well for mixtures of wrapped normal distributions with distinct mean directions. In Models D7 and D8, the mixture components are centered at 0 and $\pi/2$, respectively, corresponding to directions separated by $90^\circ$, whereas in Model D9, they are centered at 0 and $\pi$, corresponding to opposite directions separated by $180^\circ$. The concentration parameters also differ across these models, affecting the dispersion of observations around each component's mean direction. Therefore, the results indicate that the test based on the $K_k$ kernel can effectively detect dependence in the presence of distinct directional patterns in wrapped normal mixtures. However, since the models differ in both their mean directions and concentration parameters, the observed results do not allow us to attribute the superior performance of this kernel solely to the angular separation between the mixture components.



Overall, the results across all considered models indicate that the noise level, expressed through the Noise-to-Signal ratio, is one of the most important factors affecting the performance of the tests. As expected, dependence becomes easier to detect as its strength increases, resulting in higher empirical power. The presence of measurement errors reduces the power of all tests, with this effect being particularly pronounced for larger Noise-to-Signal ratios. The best performance is naturally achieved when the variables are observed without measurement errors.\\
The proposed tests, which account for the classical additive measurement error model, demonstrate good performance even in the presence of measurement errors. Moreover, under stronger dependence, their power approaches that of the distance correlation test applied directly to the uncontaminated latent variables. The differences between the considered test statistics are generally relatively small. Since test statistic $T_K$ sometimes achieves better results than $\widehat{\rho}_K^2$, while also requiring less computational time, it represents a reasonable alternative.\\
Finally, it should be noted that the simulation study considers only two repeated measurements. Since a larger number of repeated measurements is expected to provide more accurate estimates of the latent variables, the performance of test statistic $T_K$ could be further improved in settings with more repeated measurements.

\section{Application to NHANES Data: Total Cholesterol and Systolic Blood Pressure}
\label{realData}

To illustrate the independence testing procedures introduced in the previous sections, we consider data from the  \textit{National Health and Nutrition Examination Survey} (NHANES), a large survey conducted in the United States to assess the health and nutritional status of the population. The survey combines interviews, physical examinations, and laboratory analyses. We use data from the 2017–2018 survey cycle, which are publicly available and can be linked across different files using the unique participant identifier $SEQN$. The data used in this section were 
retrieved from the official website of the National Center for Health 
Statistics (NCHS), available at 
\url{https://www.cdc.gov/nchs/nhanes/}. 
The data were accessed on August 21, 2026.

We are testing the dependence between total blood cholesterol and systolic blood pressure, both of which are relevant indicators in the assessment of cardiovascular health. Total cholesterol is a lipid measured in blood and is commonly used in evaluating cardiovascular risk. In NHANES, its concentration is recorded in the variable $LBXTC$ and determined using an enzymatic laboratory assay. The survey documentation describes standardized laboratory procedures, quality assurance protocols, and quality control checks. These include repeat testing of a random subset of specimens, amounting to $2\%$ of all specimens. Although these procedures support the reliability of the reported values, they do not imply that measurement error is entirely absent. 

Systolic blood pressure is the pressure exerted by the blood on arterial walls during the contraction of the heart. The NHANES 2017–2018 protocol records three consecutive blood pressure readings after the participant has rested quietly in a seated position for five minutes. The corresponding systolic measurements are stored in the variables $BPXSY1$, $BPXSY2$, and $BPXSY3$. Standardized measurement procedures, appropriate cuff selection and examiner training are used to improve measurement accuracy. Nevertheless, blood pressure may fluctuate naturally over short periods, and recorded values may also be affected by random measurement error and temporary physiological or measurement conditions, including body position and the participant's current state. Consequently, systolic blood pressure can reasonably be represented using an additive measurement error model as a working approximation. The availability of three readings for each participant makes this data set particularly suitable to illustrate the proposed methodology. 

Let $\mathbf{X}$ denote the underlying total cholesterol level and $\mathbf{Y}$ the underlying systolic blood pressure. After merging the relevant files and removing observations with missing values in the variables of interest, the resulting sample consists of $n=5578$ participants. The observed cholesterol and blood pressure measurements are modelled as

$$
\mathbf{U}=\mathbf{X}+\varepsilon,\qquad
\mathbf{V}_j=\mathbf{Y}+\delta_j,\quad j=1,2,3,
$$

where $\varepsilon$ and $\delta_j$ represent measurement errors. Under the classical additive measurement error model, the errors are assumed to have zero means and to satisfy the relevant independence assumptions. Since three blood pressure readings are available, we use their average,

$$ \bar{\mathbf{V}}=\frac{\mathbf{V}_1+\mathbf{V}_2+\mathbf{V}_3}{3},
$$

and apply the proposed test to the sample $\{(\mathbf{U}_i, \bar{\mathbf{V}}_i)\}_{i=1}^{n}$. The hypotheses are

$$
H_0:\mathbf{X}\perp \mathbf{Y}
\qquad\text{versus}\qquad
H_1:\mathbf{X}\not\perp \mathbf{Y}.
$$

We apply the test statistic $T_K$ using three kernel choices: $K_k$, $K_l$, and the Euclidean-distance kernel $E$. For each kernel, the critical value and the $p$-value are obtained using the permutation bootstrap procedure with significance level $\alpha=0.05$ and $B=500$ bootstrap iterations.
The results for all three kernels are summarized in Table~\ref{tab:nhanes_chol_bp}. A rejection of the null hypothesis indicates evidence of dependence, although it does not by itself establish a causal relationship or determine the form of that dependence.

\begin{table}[H]
    \centering
    
    \begin{tabular}{c|cccc}
        
         Kernel $K$ & Test statistic $T_K$ & Rejection region & $p$-value
        & Decision \\
        \hline
        $E$  & 0.243 & $ [0.032, +\infty)$ & 0.002 & Reject $H_0$\\
        $K_k$  & 0.134 & $ [0.100, +\infty)$ & 0.002 & Reject $H_0$\\
        $K_l$     &0.186 & $[0.051,+\infty)$ & 0.002& Reject $H_0$\\
        
    \end{tabular}
    \caption{Independence testing results for total cholesterol
    and systolic blood pressure using different kernels.}
    \label{tab:nhanes_chol_bp}
\end{table}

\section{Concluding remarks and outlook}\label{conclusion}

In this paper, we considered independence testing in the presence of measurement errors using generalized distance correlation. Building on the invariance property of independence under additive measurement errors, we investigated kernel-based tests and proposed a simple approach based on averaging repeated measurements, taking into account the structure of the data and allowing different numbers of replicates for the two variables. The simulation results indicate that averaging can substantially improve test power, particularly under moderate dependence and higher noise levels. It is also demonstrated that the choice of kernel can considerably affect finite-sample performance, especially for circular data. The proposed approach was further illustrated through an application to NHANES data.

Several directions for future research remain open. These include investigating the asymptotic properties of the proposed statistics and developing data-driven methods for kernel selection and determining the number of repeated measurements. Another important direction is extending the proposed framework to independence testing when one or both variables are subject to censoring in addition to measurement errors. Such settings  naturally arise in survival analysis, where censoring and measurement errors may jointly affect the observed dependence structure.
This research direction could go along lines of \cite{edelmann2022consistent}, who employs the distance covariance measure to test for independence between variables subject to censoring and \cite{comte2018hazard}, who introduces the deconvolution approach  for data simultaneously affected by censoring and measurement errors.
Developing testing procedures that account for both mechanisms represents an interesting direction for further investigation.

\section*{Appendix}
\label{app:distributions}

The probability distributions used in the simulation study are presented
below.

\begin{itemize}

    \item \textbf{Multivariate normal distribution.}
    A random vector $\mathbf{X}\in\mathbb{R}^d$ follows a
    $d$-dimensional normal distribution with mean vector
    $\boldsymbol{\mu}$ and covariance matrix $\Sigma$,
    denoted by $\mathcal{N}_d(\boldsymbol{\mu},\Sigma)$,
    if its density is
    \[
    f(\mathbf{x})=
    \frac{1}{(2\pi)^{d/2}|\Sigma|^{1/2}}
    \exp\left\{
    -\frac{1}{2}(\mathbf{x}-\boldsymbol{\mu})^\top
    \Sigma^{-1}(\mathbf{x}-\boldsymbol{\mu})
    \right\}, \,\mathbf{x}\in \mathbb{R}^d.
    \]

    \item \textbf{Student's $t$ distribution.}
    The density of a standard Student's $t$ random variable with
    $\nu$ degrees of freedom is
    \[
    f(x)=
    \frac{\Gamma((\nu+1)/2)}
    {\sqrt{\nu\pi}\,\Gamma(\nu/2)}
    \left(1+\frac{x^2}{\nu}\right)^{-(\nu+1)/2},
    \qquad x\in\mathbb{R}.
    \]


    \item \textbf{Von Mises distribution.}
    The von Mises distribution, denoted by $VM(\mu,\kappa)$,
    has density
    \[
    f(\theta)=
    \frac{1}{2\pi I_0(\kappa)}
    \exp\{\kappa\cos(\theta-\mu)\},
    \qquad -\pi\leq\theta<\pi,
    \]
    where $\mu$ is the mean direction, $\kappa\geq 0$ is the
    concentration parameter and $I_0$ is the modified Bessel
    function of the first kind and order zero.

    \item \textbf{Wrapped normal distribution.}
    The wrapped normal distribution, denoted by
    $WN(\mu,\sigma^2)$, has density
    \[
    f(\theta)=
    \frac{1}{\sqrt{2\pi\sigma^2}}
    \sum_{k=-\infty}^{\infty}
    \exp\left\{
    -\frac{(\theta-\mu+2\pi k)^2}{2\sigma^2}
    \right\},
    \qquad -\pi\leq\theta<\pi,
    \]
    where $\mu$ and $\sigma^2$ are the mean and variance of the
    underlying normal distribution.

    \item \textbf{Wrapped Laplace distribution.}
    The wrapped Laplace distribution, denoted by
    $WL(\mu,b)$, has density
    \[
    f(\theta)=
    \frac{1}{2b}
    \sum_{k=-\infty}^{\infty}
    \exp\left\{
    -\frac{|\theta-\mu+2\pi k|}{b}
    \right\},
    \qquad -\pi\leq\theta<\pi,
    \]
    where $\mu$ and $b>0$ are the location and scale parameters,
    respectively.

\end{itemize}

\section*{Declaration on AI usage}
AI tools were used for grammar and language editing and code formatting. No AI tools were used to generate data. The authors take full responsibility for the accuracy of the work presented.
\section*{Funding}
The work  is supported by the Ministry of Science, Technological Development and Innovations of the Republic of Serbia (the contract 451-03-33/2026-03/200104). The results are also obtained upon work from COST Action \emph{HiTEc-Text, functional and other high-dimensional data in econometrics: New models, methods, applications, CA21163}, supported by COST (European Cooperation in Science and Technology).
\newpage

\bibliographystyle{apalike}

\end{document}